# Axial polariton dispersion reveals diameter-dependent exciton–photon coupling in individual $WS_2$ nanotubes

Shuo Kong[1,2,†], Wenhua Zhao[3,†], Peiyi He[1,2,†], Vojtěch Kundrát[4], Bingyao Liu[1,2,*], Álvaro Rodríguez Echarri[5], Reshef Tenne[6,*], Kurt Busch[3,7,*], Peng Gao[1,2,8,9,10,11,12,*]

[1] *International Center for Quantum Materials, School of Physics, Peking University, Beijing 100871, China*
[2] *Electron Microscopy Laboratory, School of Physics, Peking University, Beijing 100871, China*
[3] *Max-Born-Institut, 12489 Berlin, Germany*
[4] *Department of Chemistry, Faculty of Science, Masaryk University, 625 00 Brno, Czech Republic*
[5] *Center for Nanophotonics, NWO Institute AMOLF, 1098 XG Amsterdam, The Netherlands*
[6] *Department of Molecular Chemistry and Materials Science, Weizmann Institute of Science, Rehovot 7610001, Israel*
[7] *Humboldt-Universität zu Berlin, AG Theoretische Optik & Photonik, 12489 Berlin, Germany*
[8] *Beijing Key Laboratory of Quantum Devices, Peking University, Beijing 100871, China*
[9] *Interdisciplinary Institute of Light-Element Quantum Materials and Research Center for Light-Element Advanced Materials, Peking University, Beijing 100871, China*
[10] *Tsientang Institute for Advanced Study, Zhejiang 310024, China*
[11] *Academy for Advanced Interdisciplinary Studies, Peking University, Beijing 100871, China*
[12] *Collaborative Innovation Center of Quantum Matter, Beijing 100871, China*

The intrinsic exciton–photon coupling strength $\Omega_g$ of a single subwavelength nanostructure has remained inaccessible to conventional far-field optics, which cannot isolate one nanosized object and whose peak splitting mixes the coupling $\Omega_g$ with the exciton–cavity detuning $\Delta$. Here we use scanning transmission electron microscopy with monochromated electron energy-loss spectroscopy to measure each $WS_2$ nanotube's diameter and trace its polariton dispersion to large axial wavevectors. The polariton dispersion shows signatures of an anticrossing between a Fabry–Pérot mode and the A exciton. We extract both the coupling strength and detuning by fitting the measured dispersion. A Rabi splitting is resolvable only for diameters above 80 nm. Just above this threshold, $\Omega_g$ is small, rises to 219 meV at 115 nm, and then falls as the diameter increases further. This nonmonotonic dependence on diameter provides a means of tuning exciton–photon coupling without an external optical cavity.

Strong light–matter coupling gives rise to polaritons [1,2], hybrid quasiparticles formed through the interaction between electromagnetic modes and material excitations, with potential applications in low-threshold lasing [3], all-optical switching [4], and electric-field sensing [5]. The design of polaritonic devices therefore requires quantitative knowledge of the light–matter coupling strength. In semiconductors, excitons near resonance with optical cavity modes form exciton polaritons. Transition metal dichalcogenides (TMDCs) are particularly attractive for studying exciton polaritons because their binding energies far exceed the thermal energy at room temperature [6], enabling excitons to remain stable against thermal dissociation [7]. Furthermore, TMDC nanotubes [8] support optical resonances without an external cavity [9–11], and tight confinement of these modes within the nanoscale tube cross section can yield stronger exciton–photon coupling than in planar flakes.

Despite recent progress in optical studies of TMDC nanotubes [9–12], determining the exciton–photon coupling strength of a single nanotube remains challenging. Far-field spectroscopy has limited spatial resolution: the optical probe can sample multiple nanotubes simultaneously, so earlier studies used size-fractionated ensembles [9,10]. These measurements revealed diameter-dependent cavity modes [9,10] and signatures of strong coupling [9–11], but the resulting spectra are averaged over a range of outer diameters and cannot be assigned to individual nanotubes. At a fixed wavevector, the energy separation between the two polariton peaks depends on both the coupling strength $\Omega_g$ and the detuning $\Delta$ between the bare cavity mode and the exciton. The peak separation alone therefore does not uniquely determine the coupling strength [13]. Angle-resolved optical spectroscopy has also been used to map polariton dispersions in planar microcavities [14–18], but the diffraction-limited spot size can make it difficult to isolate the signal from an individual subwavelength nanotube. The light cone also limits the range of accessible axial wavevectors. For nanotubes with sufficiently large or small diameters, the anticrossing may lie outside this range. Measuring the polariton dispersion of an individual nanotube of known geometry therefore requires nanoscale spatial resolution and access to large axial wavevectors.

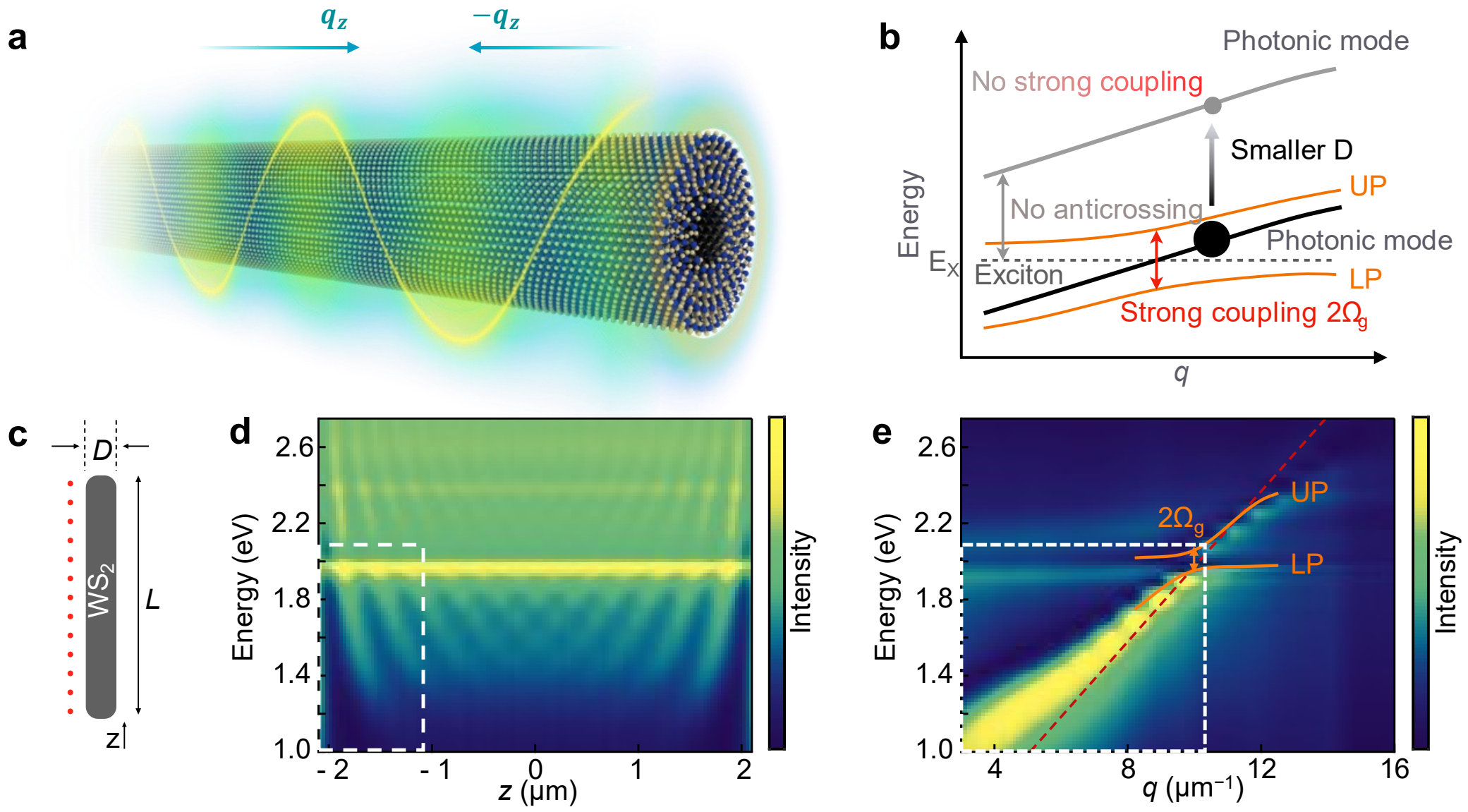

FIG. 1. Exciton polaritons in $WS_2$ nanotubes. (a) Interference between a guided wave and its reflection from the end facet produces position-dependent resonances. (b) As the diameter increases, the bare photonic dispersion shifts to lower energies and crosses the A-exciton resonance. Strong coupling gives rise to an avoided crossing between the polariton branches. (c) DGTD simulation geometry for a nanotube 90 nm in diameter and 4.2 μm long. (d) Calculated energy–position EELS map. (e) Fourier transformation along the tube axis reveals the avoided crossing. Orange curves show the dispersion calculated for an infinitely long cylinder [Fig. S4(a)]. The red dashed line marks the free-space light line. White boxes mark the regions compared with Fig. 3(c) and 3(g).

Scanning transmission electron microscopy combined with monochromated electron energy-loss spectroscopy (STEM–EELS) [19] enables measurements of polariton dispersion at large momentum transfers with subnanometer spatial resolution and an energy resolution better than 10 meV [20–23]. Herein, we use this technique to resolve exciton polaritons in individual TMDC nanotubes and quantify how their dispersion and exciton–photon coupling strength vary with nanotube diameter. We find that as the dispersive Fabry–Pérot (FP) mode approaches the A exciton resonance (∼1.96 eV), the upper and lower polariton branches exhibit an avoided crossing. Fitting each dispersion with a coupled-oscillator model yields the zero-detuning Rabi splitting $\sim 2\Omega_g$. The 115-nm-diameter nanotube exhibits the largest fitted exciton–photon coupling strength in our sample (219 meV). This coupling strength exceeds the values of approximately 100 meV or less reported for planar $WS_2$ flakes [16]. The extracted coupling strength first increases and then decreases with nanotube diameter, and a resolvable splitting is observed only for diameters greater than 80 nm.

The high refractive index of multilayer $WS_2$ [24] helps confine the optical field within the nanotube. An electron beam passing outside the sidewall can excite and probe an axial optical mode through its evanescent field. At the end facet, the mode is reflected and interferes with the directly excited wave [Fig. 1(a)]. The resulting resonances shift with beam position because the round-trip phase depends on the distance from the beam to the end facet.

In small-diameter nanotubes, the bare photonic mode lies above the A exciton. As the diameter increases, the bare mode shifts to lower energies and crosses the exciton resonance [Fig. 1(b)]. Strong coupling between the two gives rise to self-hybridized exciton polaritons [9]. Using the discontinuous Galerkin time-domain (DGTD) method [23], we calculated EELS spectra for a nanotube 90 nm in diameter and 4.2 μm long [Fig. 1(c)]. We used a solid-cylinder model because the air core has negligible effect on the spectra at this diameter [Fig. S1–S3] [25]. In the simulated EELS map [Fig. 1(d)], the A-exciton peak remains near 1.96 eV, whereas reflections from both ends produce interference fringes along the tube axis. Fourier transforming the map along this axis reveals an anticrossing between the upper and lower polariton branches with a Rabi splitting of $2\Omega_g = 123.5$ meV [Fig. 1(e)]. An independent calculation for an infinitely long cylinder reproduces both branches and yields the same splitting [Fig. S4].

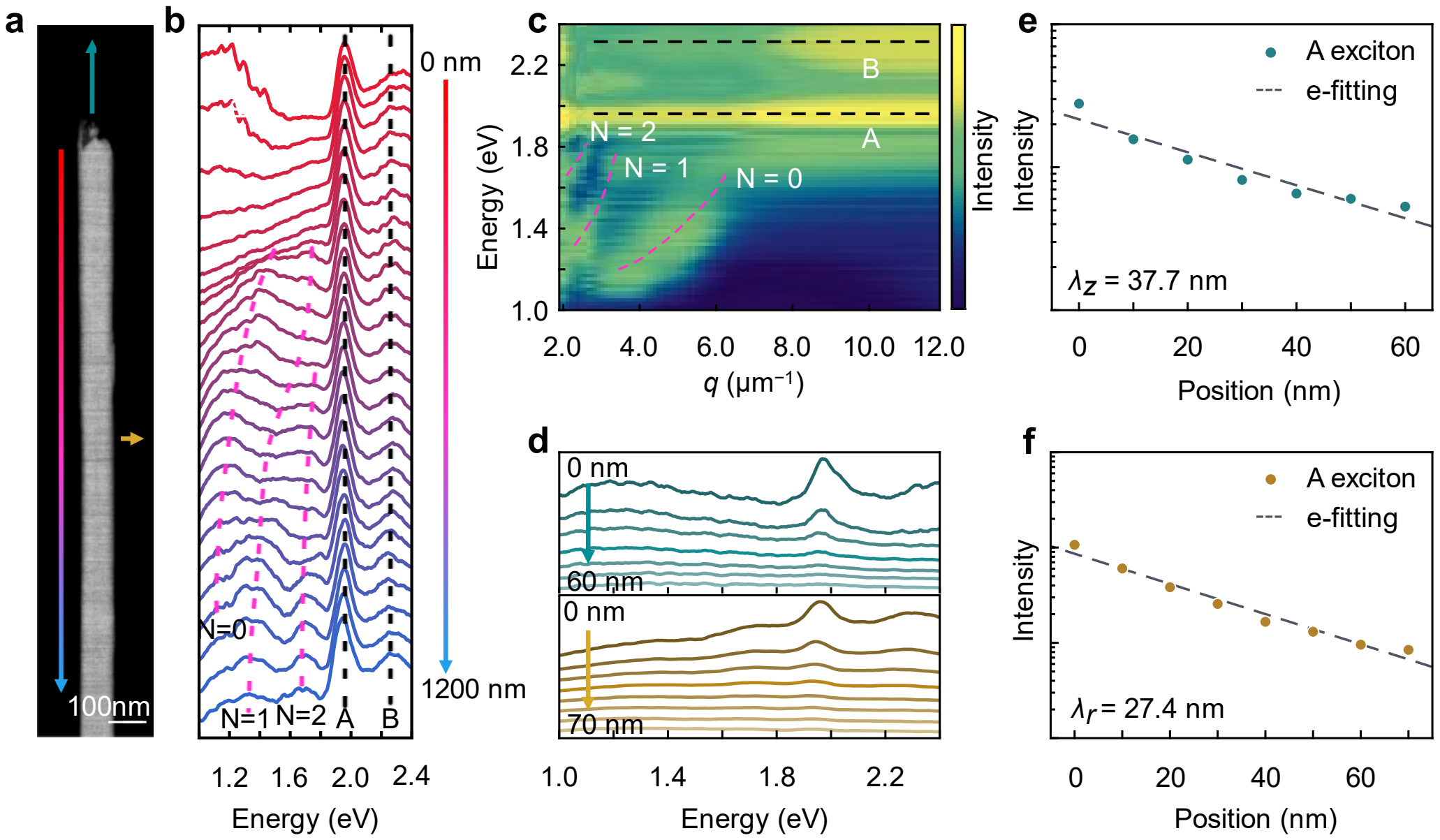

FIG. 2. Spatially resolved EELS of an 85-nm-diameter $WS_2$ nanotube. (a) High-angle annular dark-field image showing the scan directions. (b) Along the axial scan (long arrow), the resonances below the A exciton shift to higher energies as the beam approaches the end facet. (c) The three apparent branches in the dispersion map correspond to successive resonance orders of a single guided mode. (d) EELS spectra acquired in 10 nm steps away from the end facet (top, green arrow) and sidewall (bottom, yellow arrow). (e,f) Fits of the A-exciton intensity to $I(d) = I_0 \exp(-d/\lambda)$ show a shorter decay length away from the sidewall (f) than from the end facet (e).

Using STEM–EELS, we directly correlate the morphology of an individual nanotube with its local optical response [Fig. S5]. As shown in Fig. 2(a), we scan a two-dimensional region alongside an 85-nm-diameter nanotube in an aloof geometry. The field of the leaky optical mode extends beyond the sidewall, where passing electrons can excite the mode and lose energy, giving rise to a resonance. Figure 2(b) shows the spectra along the axial scan marked by the pink-to-blue arrow in Fig. 2(a). The A- and B-exciton peaks remain at 1.96 and 2.29 eV, respectively (vertical dashed guides). As the beam position approaches the end facet, three resonance peaks (labeled by $N = 0, 1, 2$) below the A-exciton energy shift to higher energies.

We convert the resonance positions to axial wavevectors using the condition for constructive interference [26,27] (Methods in the Supplemental Material [25]). The dispersion map shows three apparent branches [Fig. 2(c)], whereas calculations predict only one guided mode in this energy range below the A exciton [Fig. S4(a)]. We therefore assign the three branches to successive resonance orders of a single guided mode [Fig. S6]. Figures 2(b) and 2(c) use the same order labels ($N = 0, 1, 2$).

As the cavity field decays outside the nanotube, passing electrons couple less to the leaky mode. We acquire EELS spectra at 10 nm intervals with the electron beam in the aloof geometry. In Fig. 2(d), the spectra in the upper panel correspond to electron beam positions progressively farther from the end facet along the axis, whereas those in the lower panel correspond to positions progressively farther from the sidewall in the lateral direction. The intensity of the A-exciton peak decays exponentially with distance. As shown in Fig. 2(e-f), the characteristic decay lengths are 37.7 nm for the axial scan and 27.4 nm for the lateral scan. At 1.96 eV, the free-space wavelength is $\lambda_0 \approx 633$ nm, so these lengths correspond to approximately $\lambda_0/17$ and $\lambda_0/23$, respectively. The EELS response outside the nanotube is thus confined to a deeply subwavelength region at visible frequencies.

Changing the nanotube diameter systematically adjusts the energy detuning between the intrinsic cavity modes and the excitons. Figure 3 compares the results for nanotubes with diameters of 35, 60, 90 and 115 nm. Excitons dominate the response at 35 nm [Fig. 3(a) and 3(e)]. At 60 nm, a weak optical response emerges below the A-exciton energy [Fig. 3(b) and 3(f)]. At 90 and 115 nm, the lower polariton branch is well resolved, and the measured peak positions agree well with the calculated dispersion curves [Fig. 3(g-h)].

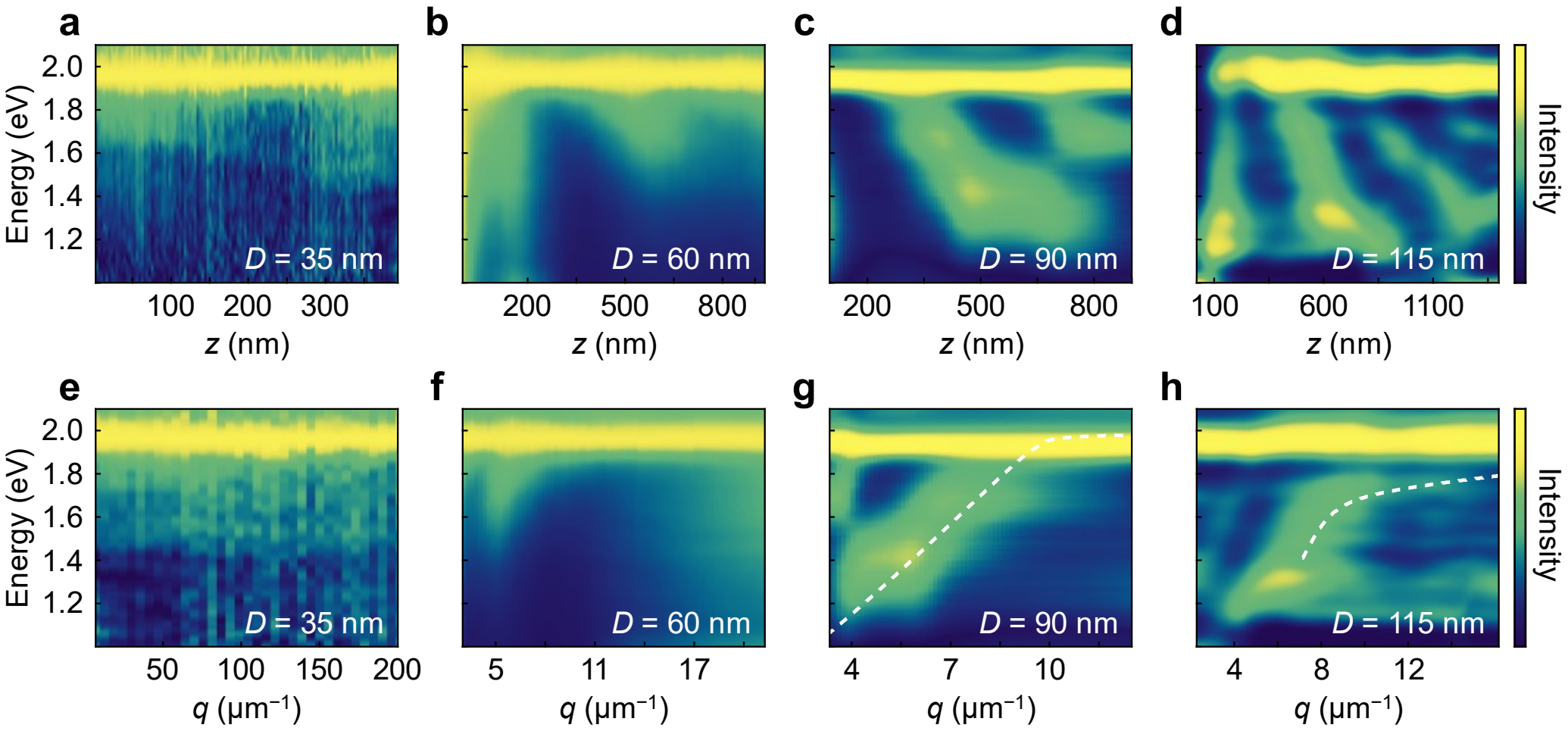

FIG. 3. Diameter dependence of the axial polariton dispersion in $WS_2$ nanotubes. (a–d) Experimental energy–position EELS maps and (e–h) corresponding energy–wavevector maps. A weak optical response emerges below the A exciton in the 60-nm nanotube (f). In the 90- and 115-nm nanotubes (g,h), the lower polariton branch is well resolved and follows the calculated dispersion (white dashed curves).

Based on the measured dispersion of each nanotube, we can determine its exciton–photon coupling strength and propagation parameters. STEM–EELS resolves the lower polariton branch over a broad range of axial wavevectors, from its dispersive low-energy segment to the nearly flat region near the A exciton. To extract the coupling energy $\Omega_g$, we fit a two-mode coupled-oscillator model [28,29] to the measured peak positions on the lower branch (Methods in the Supplemental Material [25]). The dispersion of the upper branch can be reconstructed with the fitted parameters. For the nanotube with a diameter of 90 nm, the fit gives $\Omega_g = (56 \pm 28)$ meV, corresponding to a Rabi splitting of $2\Omega_g = (112 \pm 55)$ meV [Fig. 4(a)]. For an infinitely long cylinder of the same diameter, the calculated Rabi splitting of $2\Omega_g = 123.5$ meV is in good agreement with the experimental results. For this 90-nm nanotube, the magnitude of the fitted exciton–cavity detuning at the $\Gamma$ point is 689 meV.

The fitted coupling energy $\Omega_g$ increases with diameter up to 115 nm [Fig. 4(b)]. The air core may explain why the value extracted from the measured dispersion of the 115-nm nanotube (219 meV) exceeds the prediction for a solid cylinder of the same outer diameter. For the 210-nm nanotube, the fitted value drops to 77 meV, which we interpret as an effective coupling energy (see Appendix A). Appendix B discusses possible origins of this nonmonotonic trend. For comparison, the coupling energy reported in optical measurements [11] is approximately 163 meV. Owing to the limited spatial resolution, the measurement yields only an averaged coupling strength across nanotubes of different diameters [Fig. 4(b)].

The tightly bound excitons of $WS_2$ exhibit relatively weak damping at room temperature, favoring strong exciton–photon coupling. The coupling energy of the 115-nm nanotube lies near the upper end of the values reported for systems without an added superstructure [Fig. S7] [11,14,25,30]. For an A-exciton energy of approximately 2 eV, the coupling energy of approximately 219 meV corresponds to a normalized coupling strength of $\Omega_g/E_x \approx 0.11$. This ratio makes $WS_2$ nanotubes a candidate system for exploring the physics of ultrastrong coupling.

For each nanotube, we next use the fitted lower branch to obtain the wavelength confinement factor (CF) and the deceleration factor (DF). Figure 4(c) plots CF, the ratio of the axial polariton wavevector to the free-space photon wavevector at the same energy. We obtain the group velocity from the slope of the fitted dispersion. Dividing this velocity by the speed of light in vacuum gives DF, the normalized group velocity plotted in Fig. 4(d). As the lower branch flattens near the A-exciton energy, DF tends toward zero. The increase in CF reflects axial wavelength compression and tighter confinement of the optical field, while the decrease in DF reflects slower polariton propagation. Together, these quantities characterize how strong exciton–photon coupling affects field confinement and energy transport along the nanotube. From the full dispersion of the lower polariton branch in individual $WS_2$ nanotubes, we reconstruct the anticrossing, extract the coupling strength as well as CF and DF, and identify the energy range and corresponding axial momentum transfers for excitation of the guided mode. These results clarify how self-hybridization shapes polariton propagation and can inform the design of nanophotonic devices based on exciton polaritons [1,31]. Combining these group velocities with independently measured propagation lengths could yield polariton lifetimes.

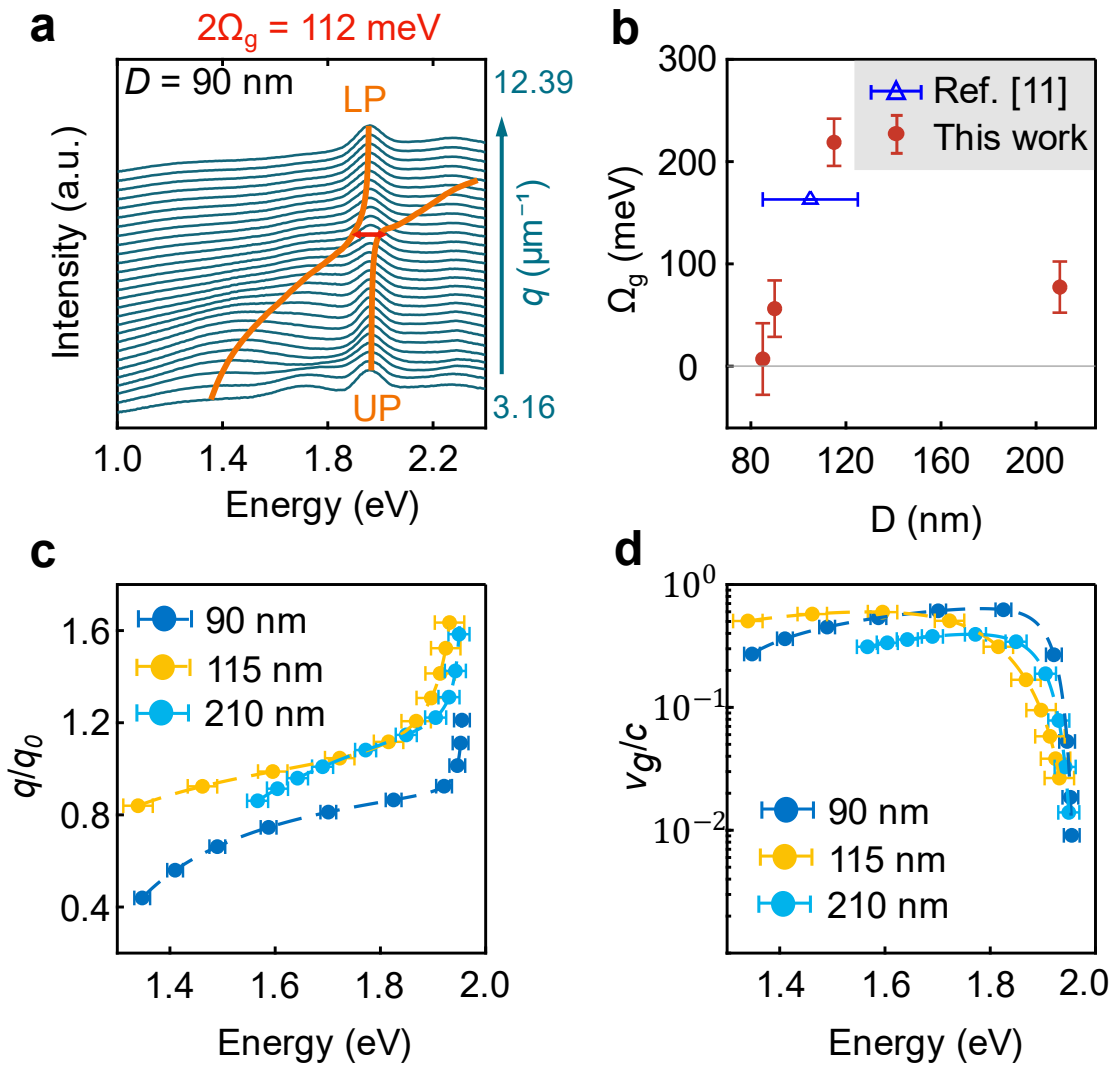

FIG. 4. Exciton–photon coupling and polariton propagation in individual $WS_2$ nanotubes. (a) Room-temperature EELS spectra of the 90-nm nanotube. Both polariton branches (orange) are reconstructed from a coupled-oscillator fit to the measured lower branch. (b) The fitted coupling energy varies nonmonotonically with diameter, peaking at 115 nm in our sample. For the 210-nm nanotube, the fit yields an effective coupling energy because several modes may contribute. The open triangle denotes the ensemble optical measurement [11]. (c,d) As the fitted lower branch flattens near the A exciton, the wavelength confinement factor increases (c) and the normalized group velocity decreases (d).

At fixed tube geometry, the measured dispersion flattens near the A-exciton energy as the axial wavevector increases, owing to hybridization of the FP mode with the A exciton [Fig. 3(g) and 3(h)]. The onset of resolvable splitting above about 80 nm is consistent with the blueshift of the bare cavity mode at smaller diameters [Fig. 1(b)]. Increasing the diameter can bring the cavity mode into resonance with the exciton, enhancing hybridization even at a fixed coupling strength. The fitted coupling energy for the 115-nm nanotube exceeds the 135 meV reported for the A exciton in planar $WS_2$ flakes [30]. In a planar flake, the FP mode is confined primarily along the surface normal. In a nanotube, the mode propagates along the axis and is confined in both transverse directions. Concentrating the optical field within the nanoscale cross section of the nanotube enhances its overlap with the excitons and thereby strengthens the coupling. These observations suggest that the size and shape of the $WS_2$ structure itself can be used to tune exciton–photon coupling without an external cavity.

Spatially resolved STEM–EELS traces the lower exciton–polariton branch of an individual $WS_2$ nanotube over a broad range of axial wavevectors. Fitting the two-mode coupled-oscillator model to the measured lower branch gives the single-tube exciton–photon coupling energy. With the fitted parameters, we reconstruct the upper branch at room temperature. The reconstructed dispersion is consistent with the DGTD simulations and the analytical calculation. Comparing individual nanotubes shows that the coupling energy rises and then falls with increasing diameter, reaching $\Omega_g \approx 219$ meV in a 115-nm-diameter nanotube. Scans extending outward from the end facet and the sidewall also yield characteristic EELS signal decay lengths of about one-twentieth of the free-space wavelength. These measurements demonstrate the capability of STEM–EELS to quantify deeply subwavelength optical responses around individual nanostructures, while providing insights into the diameter-dependent exciton–photon coupling and guiding the design of nanophotonic devices.

*Author Information*

* Bingyao Liu — Email: liubingyao@pku.edu.cn
* Reshef Tenne — Email: reshef.tenne@weizmann.ac.il
* Kurt Busch — Email: kurt.busch@physik.hu-berlin.de
* Peng Gao — Email: pgao@pku.edu.cn
† Shuo Kong, Wenhua Zhao, and Peiyi He contributed equally to this work.

*Acknowledgments* This work was supported by the National Natural Science Foundation of China (52125307 to P.G. and 12604258 to B. L.). A.R.E. acknowledges support from the European Research Council (ERC) under the European Union’s Horizon 2020 research and innovation programme (Grant Agreement No. 101019932, Quantum Electron Wavepacket Spectroscopy, QEWS). V.K. acknowledges financial support from Masaryk University under the MASH-StG/CoG project No. MuUNI/SC/2047/2025. R.T. acknowledges the support of the Magnus Konow Foundation in honor of his mother, Olga Konow Rappaport and the Perlman Family Foundation. P.G. acknowledges the support from the New Cornerstone Science Foundation through the XPLORER PRIZE.

*AI Use Disclosure* The authors used 6.3 Astra (OpenAI) for language editing and to assist in preparing the schematic in Fig. 1(a). The model also assisted in automating selected postprocessing steps based on the authors’ existing MATLAB scripts. The authors supervised and verified the AI-assisted work.

# End Matter

*Appendix A: Reliability of the extracted coupling energies*—The solid-cylinder calculation captures the overall shape of the lower branch for the 115-nm nanotube [Fig. 3(h)] but neglects the air core. By concentrating the optical field in the $WS_2$ wall, the air core may increase the field overlap with the excitons and hence the coupling energy. The two-mode coupled-oscillator model still fits the measured lower branch well [Fig. S8(b)].

$$E_{\mathrm{LP}} = \frac{1}{2}(E_{\mathrm{x}} + E_{\mathrm{c}}) - \sqrt{\Omega_{\mathrm{g}}^2 + \frac{1}{4}(E_{\mathrm{x}} - E_{\mathrm{c}})^2}$$

$$E_{\mathrm{c}} = E_0 + \alpha q^2$$

For the 210-nm nanotube, calculations reveal several dispersive modes [Fig. S4(c)]. If the modes overlap spectrally, changes in their relative weights can shift the peaks used in the fit. Structural inhomogeneities can distort the mode profiles, and residual material or $WS_2$ nanoparticles in the core can alter the local dielectric environment. A larger air core or the different field profiles of higher-order modes may also reduce the overlap with the excitons. A fit that assumes a single photonic mode can thus overestimate or underestimate the coupling energy of an individual mode. We therefore interpret 77 meV as an effective coupling energy that characterizes the combined response.

*Appendix B: Nonmonotonic dependence of the coupling energy on diameter*—With increasing diameter, the bare photonic dispersion shifts to lower energies [Fig. 1(b)], bringing the mode into resonance with the A exciton and making the splitting resolvable above about 80 nm. At a fixed energy below the exciton, the lower branch shifts to larger axial wavevectors. The increase in CF from 90 to 115 nm thus reflects greater axial wavelength compression [Fig. 4(c)]. Over the same interval, tighter transverse confinement may suppress radiative leakage and allow a distinct cavity resonance to emerge. Together, axial compression and tighter transverse confinement may enhance the overlap of the optical field with excitons in the $WS_2$ wall, favoring the onset of strong coupling and its subsequent enhancement up to 115 nm.

By 210 nm, both contributions may have largely saturated. The 115- and 210-nm nanotubes have similar CF values at 1.6–1.7 eV [Fig. 4(c)], suggesting that the downward shift of the dispersion yields little additional axial compression in this range. Once the initially leaky mode is well confined, further suppression of radiation may likewise add little to the coupling. A substantial increase in effective mode volume would reduce the electric field per photon in the $WS_2$ wall. We propose that this effect outweighs any further gain in confinement and accounts for the lower effective coupling energy at 210 nm.

Measurements of axial dispersion and wall thickness at intermediate diameters (115–210 nm), combined with mode-resolved calculations, could distinguish a decrease in single-mode coupling from a redistribution of spectral weight among modes.

# SUPPLEMENTAL MATERIAL

## Axial polariton dispersion reveals diameter-dependent exciton–photon coupling in individual $WS_2$ nanotubes

Shuo Kong[1,2,†], Wenhua Zhao[3,†], Peiyi He[1,2,†], Vojtěch Kundrát[4], Bingyao Liu[1,2,*], Álvaro Rodríguez Echarri[5], Reshef Tenne[6,*], Kurt Busch[3,7,*], Peng Gao[1,2,8,9,10,11,12,*]

[1] International Center for Quantum Materials, School of Physics, Peking University, Beijing 100871, China
[2] Electron Microscopy Laboratory, School of Physics, Peking University, Beijing 100871, China
[3] Max-Born-Institut, 12489 Berlin, Germany
[4] Department of Chemistry, Faculty of Science, Masaryk University, 625 00 Brno, Czech Republic
[5] Center for Nanophotonics, NWO Institute AMOLF, 1098 XG Amsterdam, The Netherlands
[6] Department of Molecular Chemistry and Materials Science, Weizmann Institute of Science, Rehovot 7610001, Israel
[7] Humboldt-Universität zu Berlin, AG Theoretische Optik & Photonik, 12489 Berlin, Germany
[8] Beijing Key Laboratory of Quantum Devices, Peking University, Beijing 100871, China
[9] Interdisciplinary Institute of Light-Element Quantum Materials and Research Center for Light-Element Advanced Materials, Peking University, Beijing 100871, China
[10] Tsientang Institute for Advanced Study, Zhejiang 310024, China
[11] Academy for Advanced Interdisciplinary Studies, Peking University, Beijing 100871, China
[12] Collaborative Innovation Center of Quantum Matter, Beijing 100871, China

[†] Shuo Kong, Wenhua Zhao, and Peiyi He contributed equally to this work.
[*] Corresponding authors: Bingyao Liu (liubingyao@pku.edu.cn), Reshef Tenne (reshef.tenne@weizmann.ac.il), Kurt Busch (kurt.busch@physik.hu-berlin.de), and Peng Gao (pgao@pku.edu.cn).

## METHODS

### Sample synthesis

Multiwalled $WS_2$ nanotubes were synthesized via tungsten suboxide nanowhisker precursors following published protocols [1–3]. Tetragonal hydrogen tungsten bronze (1.0 g of $H_xWO_3$, $x$ = 0.23–0.33) was spread along a 130-mm quartz ampoule with inner and outer diameters of 9 and 12 mm. The ampoule was evacuated to $1 \times 10^{-5}$ Pa, sealed and annealed in a horizontal tube furnace. Annealing at 800 °C for 30 min or at 900 °C for 60 min produced a compact, deep-blue layer of tungsten suboxide nanowhiskers on the agglomerated oxide.

The nanowhisker layer was transferred intact to a quartz boat and sulfidized in a horizontal flow reactor at 845 °C for 6 h under flowing $H_2S$ and forming gas (5% $H_2$ in $N_2$). The material turned greenish brown. The lower-temperature precursor treatment yielded predominantly multiwalled $WS_2$ nanotubes (70–80%) 100–300 μm long and below 100 nm in diameter, together with nanowires and nanobelts. Nanowhiskers grown at 900 °C for 60 min yielded nanotubes above 100 nm in diameter. The agglomerated nanotubes were ground, dispersed in methanol and drop-cast onto TEM grids.

### STEM–EELS measurements

STEM–EELS measurements were performed at room temperature using a Nion U-HERMES200 scanning transmission electron microscope operated at an accelerating voltage of 60 kV. All EELS datasets were acquired with a convergence semi-angle of 22 mrad and a collection semi-angle of 25 mrad. Exciton and exciton–polariton measurements used an energy dispersion of 5 meV per channel and a typical energy resolution of 20 meV. HAADF images were acquired with inner and outer detector acceptance semi-angles of 80 and 210 mrad. $WS_2$ nanotubes were dispersed onto carbon-film TEM grids, leaving portions of the tubes suspended. The electron beam was incident perpendicular to the tube axis and passed outside the sidewall in an aloof geometry. TEM and HAADF images of the nanotubes are shown in Supplementary Fig. S5.

### EELS data processing

All EELS datasets were processed using custom MATLAB routines. Spectra were first aligned by cross-correlation and normalized to the integrated intensity of the zero-loss peak (ZLP). Block-matching and three-dimensional filtering (BM3D) was then applied to suppress Gaussian noise, followed by Richardson–Lucy deconvolution to reduce broadening caused by the finite energy resolution. The analysis covered energy losses of 1 eV and above; at an energy resolution of approximately 20 meV, the ZLP-tail contribution was neglected in this range. Spectral peaks associated with excitons and optical or exciton–polariton modes were fitted with Gaussian line shapes to extract peak parameters. Examples of peak extraction are shown in Supplementary Fig. S8. Following the initial processing of the EELS data and most of the peak identification and fitting, 6.3 Astra (OpenAI) assisted in automating selected postprocessing steps based on the authors’ existing MATLAB scripts.

## Dispersion extraction from spatially resolved EELS

The electron beam excites a guided wave at an axial distance $z_0$ from the nanotube end facet. The reflected wave interferes with the directly excited wave, producing a position-dependent resonance [4]. We use an effective reflection phase shift of $\varphi_r = \pi/4$ to convert position to wavevector [5]. For a round-trip distance $d = 2z_0$, the resonance condition is

$$qd + \varphi_{\mathrm{r}} = 2(N + 1)\pi, \tag{1}$$

where $q$ is the axial wavevector at the dominant peak of the wavevector-resolved response for a given beam position, and $N \in \mathbb{N}_0$ labels the resonance order.

Substituting $d = 2z_0$ and $\varphi_r = \pi/4$ gives the position-to-wavevector relation

$$q = \frac{(2N+2)\pi - \varphi_{\mathrm{r}}}{2z_0} = \frac{(8N+7)\pi}{8z_0}. \tag{2}$$

Here, $N = 0$ denotes the lowest-order resonance and $N > 0$ denotes higher-order resonances of the same optical mode. For a given order, Eq. (2) converts the beam position at each resonance into the axial wavevector at the corresponding peak energy.

## Lower-branch fitting and coupling parameters

For each nanotube, we treat the A-exciton energy $E_{\mathrm{x}}$ as independent of wavevector and fit the measured peak energies to the lower eigenvalue of the two-mode coupled-oscillator model. The bare cavity-mode energy is the same for opposite propagation directions and is therefore even in the axial wavevector $q$. Over the fitted range, we retain the leading quadratic term in the bare cavity-mode dispersion. The lower-polariton energy $E_{\mathrm{LP}}$ and the bare cavity-mode energy $E_{\mathrm{c}}$ are given by

$$E_{\mathrm{LP}} = \frac{1}{2}(E_{\mathrm{x}} + E_{\mathrm{c}}) - \sqrt{\Omega_{\mathrm{g}}^2 + \frac{1}{4}(E_{\mathrm{x}} - E_{\mathrm{c}})^2}$$

$$E_{\mathrm{c}} = E_0 + \alpha q^2$$

To account for losses in the exciton and the optical mode, we introduce an effective linewidth parameter $\gamma$ in the lower-branch fit, giving

$$E_{\mathrm{LP}} = \mathrm{Re}\left[\frac{1}{2}(E_{\mathrm{x}} + E_{\mathrm{c}}) - \sqrt{\Omega_{\mathrm{g}}^2 + \frac{1}{4}(E_{\mathrm{x}} - E_{\mathrm{c}} + i\gamma)^2}\right]$$

Here, $E_0$ is the bare cavity-mode energy at $q = 0$, and $\alpha$ is the quadratic coefficient that sets the curvature of the bare cavity-mode dispersion. We take the coupling energy $\Omega_{\mathrm{g}}$ to be positive. To reduce overlap with the stronger A-exciton signal, the fit uses primarily peak positions at least 0.1 eV below the A exciton. Supplementary Figs. S8(a)–S8(c) compare the lower-branch fits with the experimental peak positions. Using the same parameters with the positive sign before the square root gives the upper-branch dispersion.

Coupling strengths are reported as $\Omega_{\mathrm{g}}$. The group velocity, deceleration factor and confinement factor are calculated from the fitted lower branch as

$$v_{\mathrm{g}} = \frac{1}{\hbar}\frac{dE_{\mathrm{LP}}}{dq}, \quad \mathrm{DF} = \frac{v_{\mathrm{g}}}{c}, \quad \mathrm{CF} = \frac{q}{q_0}, \quad k_0 = \frac{E_{\mathrm{LP}}}{\hbar c}$$

Here, $k_0$ is the free-space photon wavevector at the same energy, denoted by $q_0$ in Fig. 4(c). The coupling energy and propagation parameters are thus obtained from the same fit to the experimental lower branch.

## Analytical dispersion and DGTD simulations

We calculated the momentum-resolved EELS probability $\Gamma_{\mathrm{EEL}}(\omega, q)$ for an infinitely long $WS_2$ cylinder using the analytical solution of Maxwell’s equations in cylindrical geometry [6]. The bulk optical response represents the thick multilayer wall observed by TEM [Supplementary Fig. S5]. Maxima in the energy–wavevector maps trace the dispersion curves used for comparison with experiment and with the finite-length DGTD calculation [Supplementary Fig. S4].

For the finite structure, we solved the time-dependent Maxwell equations on a conforming tetrahedral mesh using a discontinuous Galerkin time-domain finite-element method [7,8]. The electric and magnetic fields obey

$$\partial_t \boldsymbol{H}(\boldsymbol{r}, t) = -\mu_0^{-1} \mu^{-1}(\boldsymbol{r}) \nabla \times \boldsymbol{E}(\boldsymbol{r}, t)$$

$$\partial_t \boldsymbol{E}(\boldsymbol{r}, t) = \varepsilon_0^{-1} \varepsilon^{-1}(\boldsymbol{r}) [\nabla \times \boldsymbol{H}(\boldsymbol{r}, t) - \boldsymbol{j}(\boldsymbol{r}, t)]$$

Here $\varepsilon$ and $\mu$ are the background relative permittivity and permeability. The current density $\boldsymbol{j}$ includes the moving electron and the dispersive polarization currents. The fields in each tetrahedron were expanded in local polynomial basis functions, typically of third or fourth order. Numerical fluxes couple adjacent elements, and a low-storage Runge–Kutta scheme, typically of fourth order, advances the fields in time [7]. Four Lorentz poles were fitted to the measured $WS_2$ permittivity [9]. Two auxiliary differential equations for each pole were integrated together with Maxwell’s equations [Supplementary Fig. S1 and Table S1]. Supplementary Fig. S2 shows the mesh for the 4.2-μm-long, 90-nm-diameter structure.

In the no-recoil approximation [10], the electron is a point charge $-e$ moving at constant speed $v$ on a straight trajectory, $s(t) = s_0 + vt$, where $s$ denotes distance along the beam. The induced field component parallel to the trajectory was Fourier transformed during time stepping. For each trajectory, we evaluated the loss probability per unit angular frequency from this field [11].

$$\Gamma_{\mathrm{EEL}}(\omega) = \frac{e}{\pi \hbar \omega} \int_{-\infty}^{\infty} \mathrm{d}s \, \mathrm{Re} \left[ \mathrm{E}_{\parallel}^{\mathrm{ind}}(s, \omega) \mathrm{e}^{-\mathrm{i}\omega \frac{s - s_0}{v}} \right]$$

Here, $\hbar\omega$ is the energy loss and $\mathrm{E}_{\parallel}^{\mathrm{ind}}$ is the Fourier component of the induced field along the electron path. Spectra calculated for successive beam positions form the position–energy EELS map. For the comparison in Supplementary Fig. S3, the cathodoluminescence spectrum was calculated from the frequency-resolved far-field photon emission probability [12].

## DIELECTRIC RESPONSE AND NUMERICAL GEOMETRY

The relative permittivity used in the simulations was obtained by fitting the measured $WS_2$ optical data [9] with a real background permittivity $\varepsilon_\infty = 7.125$ and four Lorentz oscillators,

$$\varepsilon(\omega) = \varepsilon_\infty + \sum_j \frac{f_j \omega_{0,j}^2}{\omega_{0,j}^2 - \omega^2 - \mathrm{i}\gamma_{\mathrm{L},j}\omega}$$

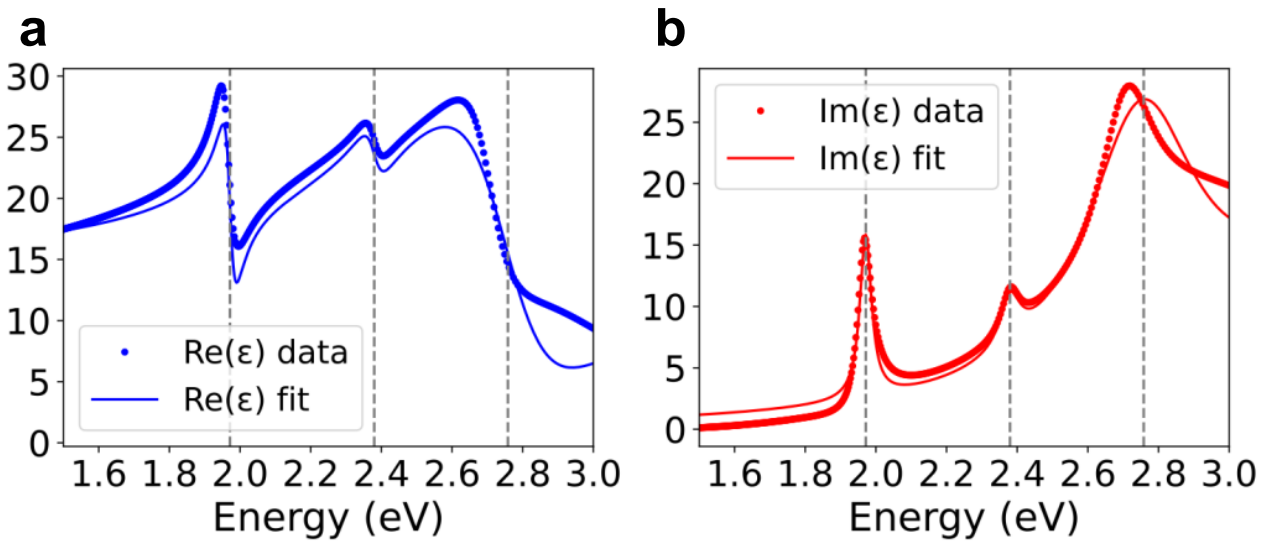

Supplementary Fig. S1 | Complex permittivity of $WS_2$. (a) Real and (b) imaginary parts of the measured permittivity (points) [9] and the four-pole fit (curves). The first three resonances correspond to the A, B and C excitons at 1.97, 2.38 and 2.76 eV, respectively (vertical dashed lines) [13]. The fourth pole accounts for the higher-energy dielectric response.

Supplementary Table S1 | Four-pole Lorentz model for $WS_2$. The oscillator strength $f_j$ is dimensionless. Resonance and damping parameters are given in energy units.

| **Pole $j$** | **Strength $f_j$** | **$\hbar\omega_{0,j}$ (eV)** | **$\hbar\gamma_{\mathrm{L},j}$ (eV)** |
| --- | --- | --- | --- |
| 1 | 0.267 | 1.971 | 0.0395 |
| 2 | 0.119 | 2.380 | 0.0702 |
| 3 | 3.091 | 2.758 | 0.392 |
| 4 | 4.158 | 3.425 | 0.841 |

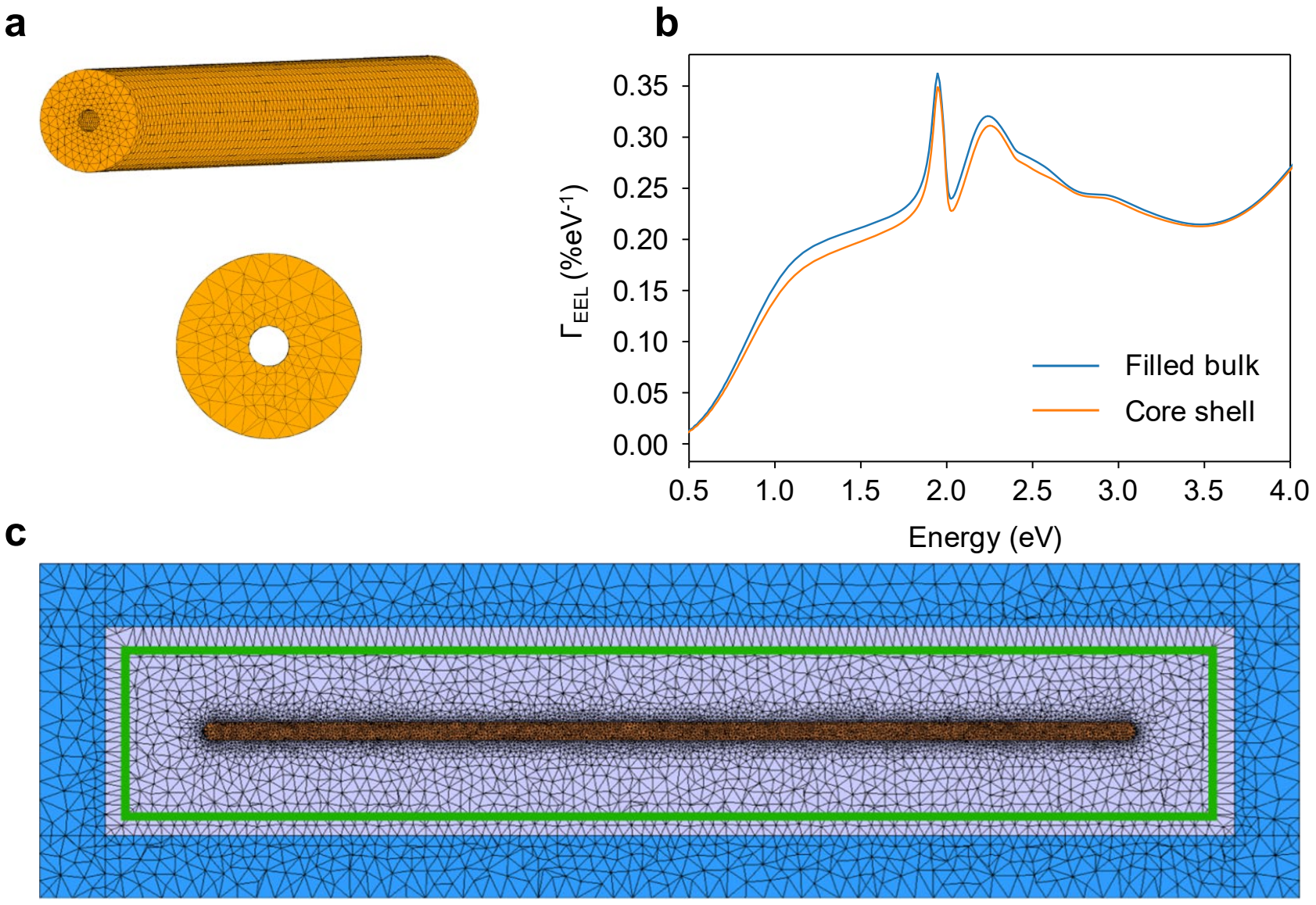

Supplementary Fig. S2 | DGTD simulations of solid and hollow $WS_2$ cylinders. (a) Perspective view and transverse cross section of the mesh for a thick-walled nanotube. (b) Calculated EELS spectra for the solid cylinder (blue) and the hollow nanotube (orange). (c) Longitudinal section through the center of the three-dimensional tetrahedral mesh generated with Gmsh [14]. The solid cylinder (orange) is 4.2 μm long and 90 nm in diameter. The scattered-field region (light purple) is bounded by a perfectly matched layer (blue). The green contour marks the surface used to obtain the far-field emission [12].

We used a maximum element size of 10 nm near the nanotube and 50–100 nm in the far field. For each of 101 perpendicular electron trajectories along the tube, the DGTD solver [7,8] propagated the fields for 200 fs. The resulting EELS spectra [11] form the position–energy map in Fig. 1(d) of the main text. We also used DGTD to compare the EELS spectra of the solid cylinder and the thick-walled nanotube [Supplementary Fig. S2]. The peaks occur at nearly the same energies but are slightly weaker for the nanotube. This agreement indicates that the hollow core, which occupies only a small fraction of the total volume, has little effect on the electromagnetic response of the nanotube.

## CALCULATED LOSS AND EMISSION SPECTRA

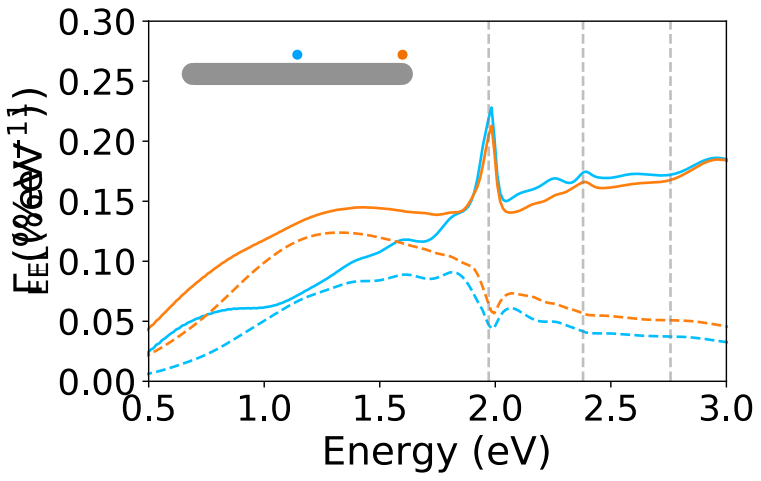

Supplementary Fig. S3 | Calculated EELS and cathodoluminescence spectra at two beam positions. Solid and dashed curves denote EELS and cathodoluminescence, respectively. Colors identify the two beam positions in the inset. The vertical dashed lines mark the Lorentz resonances within the plotted energy range (Table S1). Both loss spectra have a prominent A-exciton peak, a weaker B-exciton feature and little structure at the C-exciton energy. The emission spectra dip near the A exciton. The oscillations arise from axial Fabry–Pérot resonances of the finite tube.

EELS measures the total energy lost by the electron, whereas cathodoluminescence measures photon emission into the far field [10,12]. This distinction is analogous to that between optical extinction and scattering in dichalcogenide nanotubes [15].

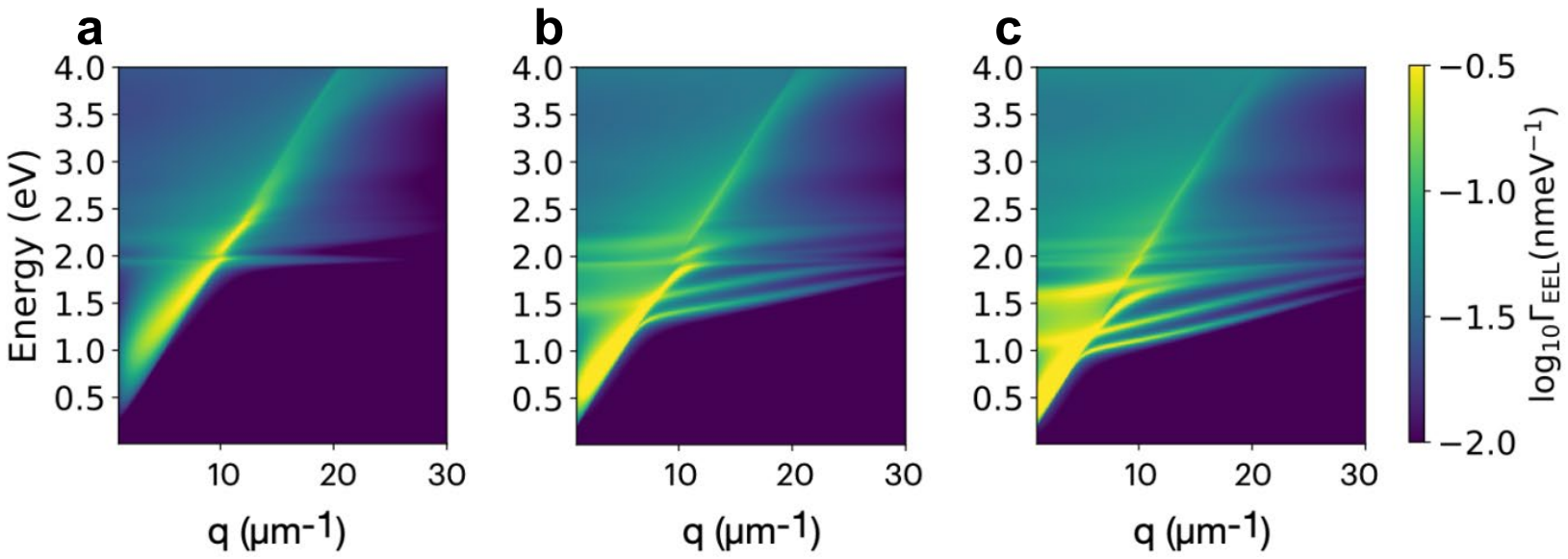

Supplementary Fig. S4 | Momentum-resolved EELS in the infinite-cylinder model. Calculated loss probability $\Gamma_{EEL}(\omega, q)$ for $WS_2$ cylinders with diameters of (a) 90, (b) 150 and (c) 210 nm. The electron passes perpendicular to the cylinder axis at a distance of 5 nm from the surface. The color scale is logarithmic.

The analytical solution for an infinitely long cylinder [6] gives the loss probability as a function of energy and axial wavevector. Local maxima trace the mode dispersions. The upper and lower branches extracted from the 90-nm map are superimposed on the Fourier-transformed DGTD map in Fig. 1(e) of the main text and give the calculated splitting of $2\Omega_g \approx 123.5$ meV.

## NANOTUBE STRUCTURE AND AXIAL RESONANCE ORDER

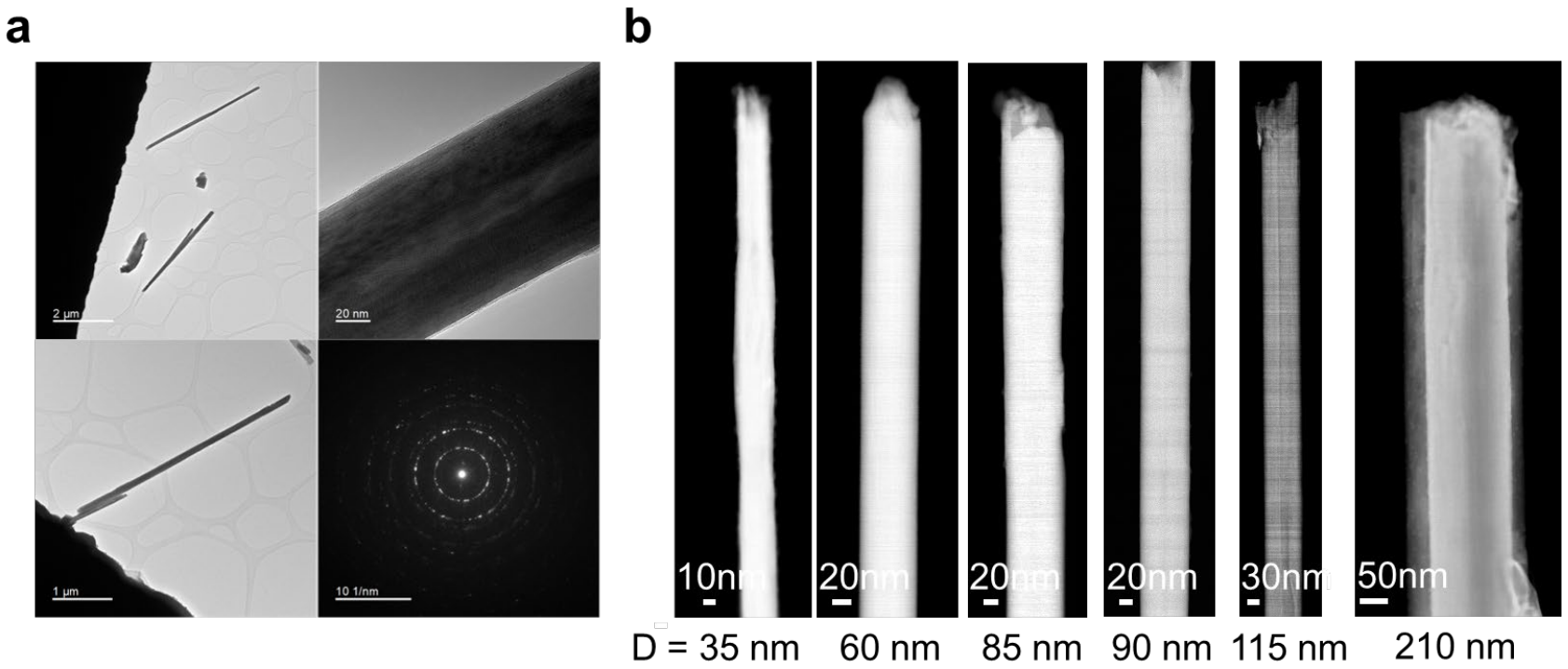

Supplementary Fig. S5 | Structure and diameters of the nanotubes. (a) TEM images and an electron diffraction pattern from a representative nanotube. The images show a thick multilayer wall, and the distribution of diffraction spots along rings indicates a spread of layer orientations. We therefore model the wall with the optical response of bulk $WS_2$. (b) HAADF images of the $WS_2$ nanotubes, arranged by increasing outer diameter (35, 60, 85, 90, 115 and 210 nm).

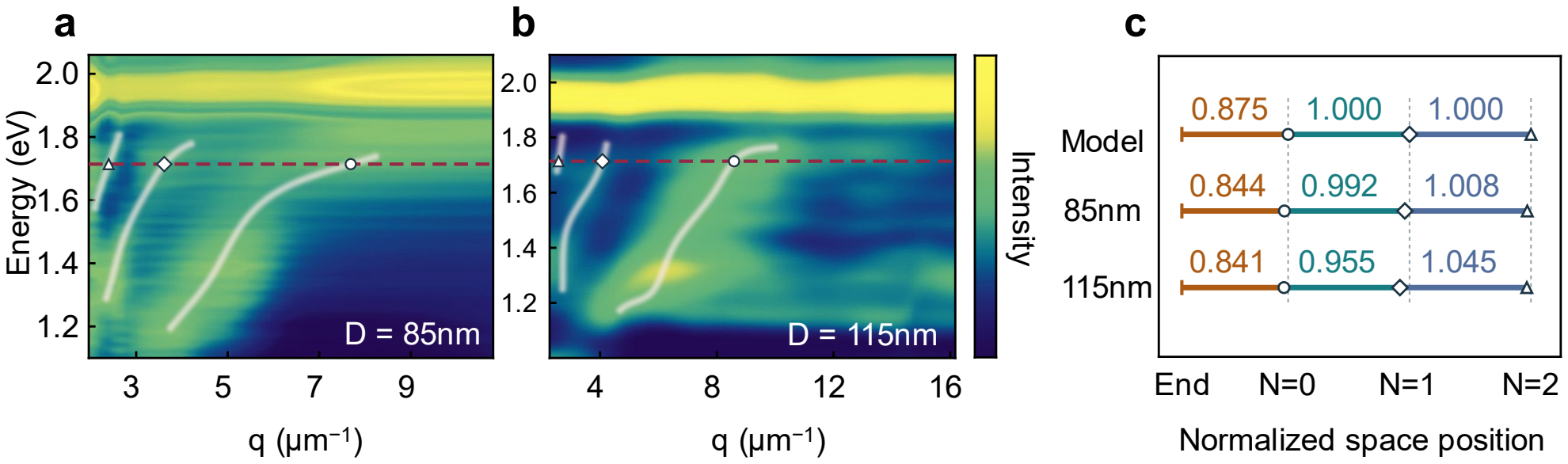

Supplementary Fig. S6 | Successive resonance orders of a single guided mode. (a,b) Energy–wavevector maps of the 85- and 115-nm nanotubes, obtained by applying the $N = 0$ position to wavevector conversion to all peaks. (c) The intervals from the end facet to the first peak and between successive peaks, normalized at each energy and then averaged over different energies. The measured ratios agree with the model prediction for $N = 0$, 1 and 2.

For a guided mode with dispersion $E(q)$, the resonance condition at a fixed energy gives the distance of order $N$ from the end facet as $x_N = (8N + 7)\pi/(8q)$. The maps in (a,b) instead use the $N = 0$ relation $q_{app} = 7\pi/(8x_N)$ for every peak, so each resonance order appears as a separate branch. As the energy and $q$ change, the peak positions move, but the interval ratios remain fixed. We therefore normalize the intervals at each energy by $s = (x_2 - x_0)/2$ and average the normalized values over different energies:

$$\frac{x_0}{s} = \frac{7}{8} = 0.875, \quad \frac{(x_1 - x_0)}{s} = 1, \quad \frac{(x_2 - x_1)}{s} = 1.$$

The measured ratios agree with these predictions, confirming that the three branches in Figs. 2(b) and 2(c) arise from successive resonance orders of the same guided mode [4,5].

## LOWER-BRANCH FITTING AND COMPARISON OF COUPLING STRENGTHS

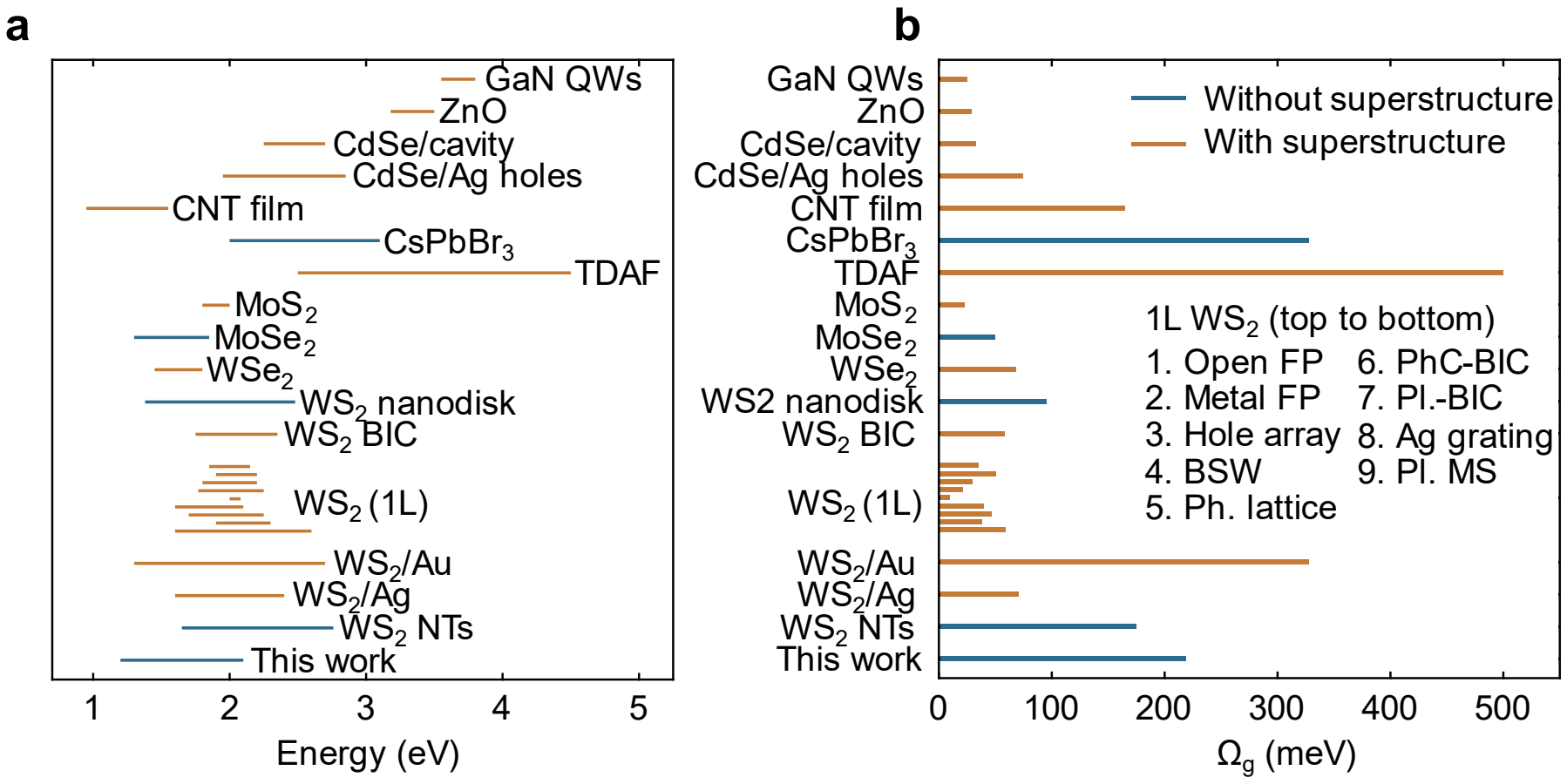

Supplementary Fig. S7 | Comparison of exciton–polariton energies and coupling strengths. (a) Energy ranges supporting exciton polaritons in the nanotubes studied here and in previously reported systems. (b) Corresponding exciton–photon coupling energies $\Omega_g$ [16–38]. The horizontal bars in both panels are blue for systems without an added superstructure and orange for systems with one. For monolayer $WS_2$, the nine rows follow the resonator configurations listed in panel (b), from the open Fabry–Pérot cavity to the plasmonic metasurface. The bottom row gives the room-temperature measurements on individual $WS_2$ nanotubes.

Exciton–photon coupling has been measured in systems ranging from semiconductor microcavities to monolayers coupled to plasmonic resonators and self-hybridized semiconductor waveguides [16–44]. Supplementary Fig. S7(a) compares the nanotube energy range with those of conventional semiconductors, other TMDCs, $WS_2$ coupled to external resonators, self-hybridized $WS_2$ structures, carbon nanotubes, perovskites and organic materials. Supplementary Fig. S7(b) compares the coupling energies of systems with and without added superstructures. In the nanotubes, varying the diameter alone tunes the coupling from small values near the critical diameter to more than 200 meV without an added resonator. The coupling energy of the 115-nm nanotube ranks among the highest for systems without an added superstructure in Supplementary Fig. S7(b). It exceeds the $WS_2$ nanodisk and nanotube-ensemble values and approaches those achieved with specially engineered resonators.

Together with the nanoscale external EELS response shown in Figs. 2(d)–2(f) of the main text, an individual nanotube combines strong intrinsic hybridization with a near field extending beyond the tube wall. These properties provide a platform for studying interactions between self-hybridized modes and localized optical components.

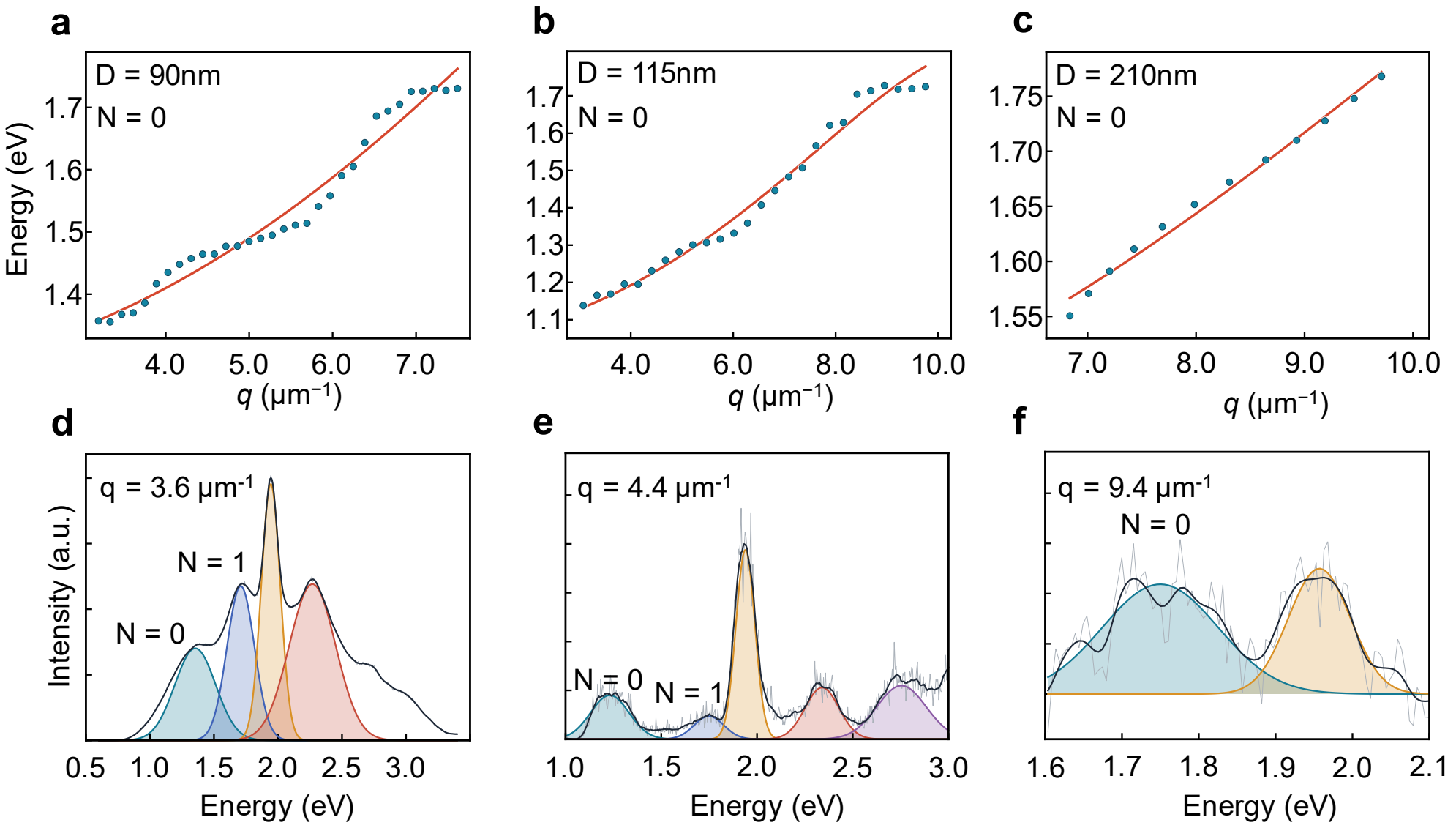

Supplementary Fig. S8 | Lower-branch fits and Gaussian decomposition of EELS spectra. (a–c) Experimental peak energies (blue points) and fitted lower polariton branches (red lines) for $WS_2$ nanotubes with diameters of 90, 115 and 210 nm, respectively. (d–f) Representative fits to local EELS spectra. Shaded components indicate the Gaussian peaks. The weaker optical resonances are enhanced in amplitude for display. As a polariton peak approaches the stronger A-exciton peak, the two components overlap. The dispersion fits therefore use primarily peak positions at least 0.1 eV below the A exciton.

---

## SUPPLEMENTARY REFERENCES